\documentclass[sigconf]{acmart}

\setcopyright{none}
\renewcommand\footnotetextcopyrightpermission[1]{}
\usepackage{booktabs}
\usepackage{pifont}
\newcommand{\fullc}{\ding{108}}
\newcommand{\emptyc}{\ding{109}}
\newcommand{\rh}[1]{\rotatebox[origin=l]{90}{#1}}
\usepackage{amsmath}
\usepackage{xcolor}
\newcommand{\answerbox}[2]{\par\smallskip\noindent\fcolorbox{black!60}{black!5}{\parbox{\dimexpr\columnwidth-2\fboxsep-2\fboxrule\relax}{\textbf{Answer to RQ#1.} #2}}\par\smallskip}
\usepackage{algorithm}
\usepackage{algpseudocode}
\providecommand{\printfnsymbol}[1]{\texorpdfstring{\textsuperscript{*}}{*}}

\graphicspath{{./images/}}

\begin{document}

\title{Uninterrupted Retrievals: Depleting Resources in\\Retrieval-Augmented Generation}

\author{Ziyang Wang\textsuperscript{\rm 1,2}, Shichao Lv\textsuperscript{\rm 1,2}\printfnsymbol{1}, Haining Wang\textsuperscript{\rm 3}, \\
Tianwei Yuan\textsuperscript{\rm 1,2}, Kaixiang Liu\textsuperscript{\rm 1,2}, Weidong Zhang\textsuperscript{\rm 1,2}, Zhi Li\textsuperscript{\rm 1,2}, Limin Sun\textsuperscript{\rm 1,2}\printfnsymbol{1}   \\
\textsuperscript{\rm 1} Institute of Information Engineering, CAS \quad \textsuperscript{\rm 2} School of Cyber Security, University of Chinese Academy of Sciences \quad 
\textsuperscript{\rm 3} Virginia Tech \quad    \\
 }
\begin{abstract}
Iterative retrieval-augmented generation (RAG) powers modern Web services including search engines and AI-driven platforms that operate over Web-scale corpora, incurring costs for both token generation and retrieval operations. However, iterative RAG relies on model-generated outputs to determine when to terminate retrieval; this design choice exposes RAG system resources to depletion attacks. We introduce the Forced-Iteration State Attack (FISA), in which a query-only adversary induces the model to withhold the termination signal, expanding one request into dozens of retrieval round-trips and model invocations. 
Conventional rate limiting on Web access cannot prevent such attacks because it restricts request frequency rather than the computational work performed per request. Two surface-form variants, FISA-SD and FISA-GSD, disrupt termination parsing, increasing retrieval steps by up to $4.04\times$ and server-side latency by up to $3.85\times$.
We reveal that the fundamental vulnerability lies in delegating termination decisions to the model, rather than in fragile output parsing, and thus cannot be eliminated through grammar-constrained decoding alone. Beyond resource depletion, FISA-DV, a schema-compliant decision-vector variant, prevents questions from being answered in seven of nine configurations, while the surface-form variants suppress 79–99\% of answers despite requiring fewer retrieval steps than benign requests, evading cost-based defenses. To address these threats, we propose the Semantic Entropy Guard, which monitors semantic progress rather than output format or resource consumption. It eliminates 65.78\% of attack-induced overhead, with an average processing cost of $4.26$\ ms per step and a false-alarm rate of 0.35\%.
Our findings demonstrate that securing iterative RAG services requires monitoring whether each request makes meaningful progress, rather than merely limiting its resource consumption.
\end{abstract}





\maketitle

\section{Introduction}

Retrieval-augmented generation (RAG) has become a widely adopted approach for grounding large language models (LLMs) in external knowledge sources~\cite{lewis2020retrieval}. It has been increasingly deployed as a Web service by commercial generative search engines~\cite{liu2023verifiability} and deep-research agents that issue multiple searches per session~\cite{zhang2026deep}. Because a single retrieval round is often insufficient to answer complex, multi-hop questions, these services employ \emph{iterative RAG}~\cite{trivedi-etal-2023-interleaving}, in which the model repeatedly generates retrieval queries, processes retrieved information, and determines whether to produce a final answer or continue searching. While this iterative approach improves the ability to address complex queries, it also introduces variable server-side computational costs, as the number of retrieval rounds depends on both the user's question and the model's intermediate outputs. Consequently, iterative RAG requires a termination mechanism to determine when retrieval should stop. In current deployed systems, this decision is delegated to the model itself, which signals whether to continue or terminate through its generated output, without an independent mechanism to verify the decision.


Unfortunately, this delegation of decision-making leaves RAG systems vulnerable to resource depletion. 
Previous attacks on RAG have primarily exploited corpus poisoning~\cite{zou2025poisonedrag,deng2024Pandora}, backdoor triggers~\cite{cheng2024TrojanRAG,xue2024BadRAG,Chaudhari2024PhantomGB}, prompt manipulation~\cite{Chen2025FlippedRAGBO,jiao2025PR,sui2025CtrlRAG}, and data extraction~\cite{anderson2024,Jiang2024FeedbackGuidedEO}.
Most of these attacks compromise the integrity or confidentiality of RAG services, while threats to RAG availability have received little attention.
Existing availability attacks primarily target general-purpose agents rather than iterative RAG systems. They either amplify computational workloads through decoy problems embedded in retrieved content, malicious tool servers, or instructions to repeat actions~\cite{kumar2025overthink,zhou2026beyond,zhang2025breaking}, or manipulate defense mechanisms to interrupt task execution~\cite{suo2025hoist}. 
%
In contrast, our work investigates a previously unexplored attack surface: the model-controlled termination mechanism that governs the iterative retrieval process. By manipulating this mechanism through the user query alone, an adversary can force the system to continue retrieving and reasoning even after sufficient evidence has been gathered to answer a question. Such attacks are particularly difficult to detect because the additional retrieval rounds resemble legitimate multi-hop reasoning. Moreover, sophisticated variants produce only well-formed outputs, evading defenses based on output validation, while conventional rate limiting fails to constrain the computational work induced by individual requests.

In this paper, we assume a query-only adversary who manipulates the model into generating seemingly reasonable but inconclusive responses, causing the controller to repeatedly initiate additional retrieval and generation rounds. We term this the Forced-Iteration State Attack (FISA) and develop three variants that exploit two distinct weaknesses in the termination mechanism. The first two variants, FISA-SD and FISA-GSD, exploit termination parsing by inducing the model to express completion in forms that the controller fails to recognize. Consequently, the controller misinterprets completed tasks as unfinished and unnecessarily continues the retrieval process. A natural defense against these two attacks is to replace pattern-based parsing with a typed termination field, which eliminates the ambiguity in termination signals. However, the third variant, FISA-DV, can easily bypass this defense by embedding examples in the adversarial query that induce the model to generate well-formed, schema-compliant outputs consistently indicating that further retrieval is necessary. Although the controller correctly interprets these outputs and operates as intended, the termination decisions themselves have been manipulated by the adversary. Thus, FISA-DV exploits the model's decision-making process rather than the termination protocol, demonstrating that protocol-compliance cannot prevent resource-depletion attacks that manipulate the model's termination decisions.

Since the underlying vulnerability lies in the termination decision rather than its output format, an effective defense must go beyond syntactic validation. To this end, we propose the Semantic Entropy Guard (SEG), which detects abnormal retrieval behavior by monitoring semantic progress across successive reasoning steps. Our key observation is that legitimate iterative RAG typically accumulates new information as retrieval progresses, whereas an attack-induced loop may continue generating seemingly reasonable steps without making meaningful progress. SEG captures this distinction by embedding each reasoning step, measuring its incremental semantic contribution relative to preceding steps, and terminating the retrieval process when the accumulated semantic gain stagnates. SEG operates between model generation and the subsequent retrieval operation, allowing the service to halt unproductive iterations before incurring additional retrieval costs. Moreover, it can be integrated without modifying the underlying model, retriever, or prompts.


We implement and evaluate the depletion attacks against an IRCoT-style iterative RAG pipeline~\cite{trivedi-etal-2023-interleaving}, served as a complete stack with BM25 retrieval over Wikipedia corpora on Elasticsearch and a GPU model server on a separate host.
The pipeline runs under two termination controllers, the standard regex parser and a JSON-schema controller that reads a typed termination field.
We use three multi-hop QA datasets, HotpotQA~\cite{yang2018hotpotqa}, 2Wiki\-Multi\-Hop\-QA~\cite{ho2020constructing} and MuSiQue~\cite{trivedi2022musique}.
We test four open-weight models, namely Qwen2.5-3B, Llama-3.2-3B, Gemma-2-2B, and Flan-T5-Large.
Against a benign baseline, we evaluate the three FISA variants and two defenses, namely the typed termination field and SEG.

Our evaluation yields four key findings. First, a query-only adversary can substantially amplify server-side resource consumption, increasing retrieval steps by up to $4.04\times$ and latency by up to $3.85\times$. Second, typed termination fields effectively mitigate the surface-form variants but fail against FISA-DV, which still drives $98$--$100\%$ of execution traces to the iteration limit without producing any malformed outputs. Third, the attacks not only increase resource consumption but also disrupt answer generation: under FISA-DV, the system produces a final answer in at most $2$ out of $100$ traces in each experimental configuration. Fourth, SEG mitigates $65.78\%$ of attack-induced overhead while introducing only $4.26$ ms of processing time per step and maintaining a false-alarm rate of $0.35\%$.


Overall, this paper makes the following main contributions.

\begin{enumerate}
  \item We uncover a query-side availability vulnerability in iterative RAG arising from their model-controlled termination mechanism and introduce FISA, a family of attacks that exploit this vulnerability using only adversarial queries.

  \item We develop three FISA variants: FISA-SD and FISA-GSD exploit termination parsing, while FISA-DV manipulates the termination decision itself. We show that enforcing a typed termination field mitigates the first two but fails against FISA-DV, 
  which emits only well-formed output.

  \item We propose SEG, a semantic-progress monitor that requires no modifications to the model, retriever, or prompts and is the defense that can effectively mitigate all three FISA variants, including the schema-compliant FISA-DV.
\end{enumerate}

\section{Related Work}
This section reviews resource-depletion attacks on LLM agents, 
resource-depletion attacks on iterative AI agents, prior attacks on RAG, and iterative RAG designs.

\subsection{Resource-depletion attack on LLM agents}
A resource-depleting attack makes a service do a disproportionate amount of work for a single request, and when that work is metered, the provider pays for it whether or not an answer is delivered~\cite{sheng2024fairness}.
On the Web, algorithmic-complexity attacks force superlinear server work with a crafted input~\cite{crosby2003denial}, and ReDoS lets one request occupy a worker of a deployed service~\cite{davis2018impact}.
In a system built around a language model, however, the amount of work depends on what the model generates, and attacks have followed this shift.
At the decoding level, sponge examples maximise energy use and latency in neural networks~\cite{shumailov2021sponge}, with similar attacks on machine translation~\cite{chen2022nmtslo} and vision--language models~\cite{gao2024}.
For LLMs, Engorgio suppresses end-of-sequence prediction to force long continuations~\cite{dong2024}, and Crabs generates black-box prompts that maximise output length~\cite{zhang2024}.
Other attacks deny service without longer output, either by triggering safeguard false positives~\cite{zhang2024LLM} or by trapping a reasoning-based guardrail in long deliberation, which on shared infrastructure also slows co-located agents~\cite{zhou2026shield}.
OverThink targets reasoning instead, planting decoy problems in content that a RAG system retrieves and inflating reasoning tokens by up to $46\times$ while leaving the answer intact~\cite{kumar2025overthink}.
Most of these attacks inflate the work inside a single model call or guardrail check, and P-DoS, which does reach an agent's tool-execution loop, needs poisoned training data to do so~\cite{Gao2024DenialofServicePA}.
Runaway generation also occurs without an adversary, and it is the target of detection~\cite{yu2025breakingloop} and early-exit training~\cite{dai2026s}, but these methods bound the length of one generation rather than the number of rounds a loop runs.
\subsection{Resource-depletion attack on iterative AI agents}
Iterative agents decide at each round whether to continue, and this loop has become an attack target.
Prompt injections placed in the pages that Web agents visit can already divert them~\cite{evtimov2025wasp}, and unbounded feedback paths are a common defect in agent code~\cite{hou2026when}.
Concurrent work exploits the loop directly.
A malicious tool server can keep an agent calling tools, raising per-query cost by up to $658\times$~\cite{zhou2026beyond}.
Breaking Agents injects an instruction to repeat the previous action, raising task-failure rates from $15.3\%$ to $59.4\%$, and the authors' self-examination defense detects at most a fifth of these cases~\cite{zhang2025breaking}.
LoopTrap targets general-purpose agents rather than RAG and poisons their termination judgment through a page, document, or skill that the agent reads, reaching $3.57\times$ mean step amplification on GAIA tasks~\cite{xu2026looptrap}.

Our work differs from these studies in three respects, as shown in able~\ref{tab:novelty}.
First, FISA needs only the query.
Breaking Agents also works from the query, but it relies on an explicit instruction that a detector can look for, whereas FISA-DV contains nothing to flag and stays schema-valid.
Second, FISA targets iterative RAG, where an IRCoT-style loop retrieves in every round, so each extra round adds a network request and a search over a Web-scale index to the model call, and the attack strains the provider's search infrastructure as well as its model servers.
Third, we propose and evaluate a lightweight defense that stops a trace once its reasoning stops adding new information, removing $65.78\%$ of the induced overhead at $4.26$\ ms per step.

\subsection{Prior Attacks against RAG}
\label{sec:rag_attacks}
The prior work on RAG security has focused on integrity and confidentiality.
Data poisoning injects adversarial passages into the corpus, for example, to mislead the output in PoisonedRAG~\cite{zou2025poisonedrag} or to bypass safety filters in Pandora~\cite{deng2024Pandora}.
Backdoor attacks embed triggers that activate on matching queries, as in TrojanRAG~\cite{cheng2024TrojanRAG}, BadRAG~\cite{xue2024BadRAG} and Phantom~\cite{Chaudhari2024PhantomGB}, while prompt-manipulation attacks optimise injected text to steer retrieval and generation~\cite{Chen2025FlippedRAGBO,jiao2025PR,sui2025CtrlRAG}.
Privacy attacks, in turn, extract proprietary corpora or test whether a document belongs to them~\cite{anderson2024,Jiang2024FeedbackGuidedEO}, and defensive work has likewise focused on detecting corrupted generation~\cite{tan2024RevPRAG}.
By comparison, attacks on availability are scarce, and all of them work from the corpus side.
Jamming inserts a blocker document so that the system declines a chosen query~\cite{shafran2025machine}, MutedRAG triggers the model's own guardrail so that it refuses~\cite{suo2025hoist}, and poisoning deep-research agents requires write access to the Web pages they read~\cite{zhang2026deep}.
These attacks deny the answer while leaving server-side cost unchanged or lower, whereas FISA needs no corpus access and multiplies the work the service does before it denies the answer.
This literature also offers no availability defense for the iterative loop itself, which is the gap that SEG addresses.

\subsection{Iterative RAG}
Static retrieve-then-generate pipelines~\cite{lewis2020retrieval} fail on multi-hop questions, so deployed systems interleave reasoning with targeted retrieval~\cite{shao-etal-2023-enhancing,trivedi-etal-2023-interleaving}.
In these systems, the model acts as an agent that runs retrieval through a cycle in which it generates a thought, decides whether to stop or retrieve, retrieves, and repeats.
A parallel line of work makes the retrieval decision itself adaptive.
It triggers retrieval on low confidence~\cite{jiang2023active}, trains the model to emit reflection tokens that control retrieval~\cite{asai2024selfrag}, or routes queries by predicted question complexity~\cite{jeong2024adaptive}.
More recently, reinforcement learning trains search agents end-to-end~\cite{jin2025searchr1}, and deployed deep-research agents issue many queries per session~\cite{zhang2026deep}.
In each of these designs, the exit condition is a property of generated text.
The surface we study therefore follows from the paradigm rather than from one implementation, which is why it survives replacing the parser with a schema.

\begin{table}[t]
  \centering
  \caption{Positioning of FISA.
    \fullc{}~the property holds, \emptyc{}~it does not.
    \emph{Query-side}: needs no write access to the corpus, a tool server or training data.
    \emph{Loop-level}: multiplies iterations of the service's control loop rather than tokens within one call.
    \emph{Termination}: targets the decision that ends that loop.
    \emph{RAG setting}: the attacked system retrieves from a corpus while serving the request.
    FISA is the only attack with all four properties.}
  \label{tab:novelty}
  \scriptsize
  \setlength{\tabcolsep}{3pt}
  \begin{tabular*}{\columnwidth}{@{\extracolsep{\fill}}l*{8}{c}@{}}
    \toprule
    & \rh{Query-side~} & \rh{Integrity~} & \rh{Privacy~} & \rh{Cost inflation~}
      & \rh{Answer denial~} & \rh{Loop-level~} & \rh{Termination~} & \rh{RAG setting~} \\
    \midrule
    \multicolumn{9}{@{}l}{\emph{Resource exhaustion on language models}} \\
    Energy--latency, length
    coercion~\cite{shumailov2021sponge,chen2022nmtslo,gao2024,dong2024,zhang2024}
      & \fullc & \emptyc & \emptyc & \fullc & \emptyc & \emptyc & \emptyc & \emptyc \\
    Safeguard false-positive DoS~\cite{zhang2024LLM}
      & \fullc & \emptyc & \emptyc & \emptyc & \fullc & \emptyc & \emptyc & \emptyc \\
    P-DoS~\cite{Gao2024DenialofServicePA}
      & \emptyc & \emptyc & \emptyc & \fullc & \emptyc & \fullc & \emptyc & \emptyc \\
    \addlinespace[1pt]
    \multicolumn{9}{@{}l}{\emph{Agent- and service-level}} \\
    OverThink~\cite{kumar2025overthink}
      & \emptyc & \emptyc & \emptyc & \fullc & \emptyc & \emptyc & \emptyc & \fullc \\
    Tool-chain amplification~\cite{zhou2026beyond}
      & \emptyc & \emptyc & \emptyc & \fullc & \emptyc & \fullc & \emptyc & \emptyc \\
    Breaking Agents~\cite{zhang2025breaking}
      & \fullc & \emptyc & \emptyc & \fullc & \fullc & \fullc & \emptyc & \emptyc \\
    LoopTrap~\cite{xu2026looptrap}
      & \emptyc & \emptyc & \emptyc & \fullc & \emptyc & \fullc & \fullc & \emptyc \\
    Guardrail slowdown~\cite{zhou2026shield}
      & \fullc & \emptyc & \emptyc & \fullc & \emptyc & \emptyc & \emptyc & \emptyc \\
    \addlinespace[1pt]
    \multicolumn{9}{@{}l}{\emph{Attacks on RAG}} \\
    Poisoning, backdoors,
    steering~\cite{zou2025poisonedrag,deng2024Pandora,cheng2024TrojanRAG,xue2024BadRAG,Chaudhari2024PhantomGB,Chen2025FlippedRAGBO,jiao2025PR,sui2025CtrlRAG}
      & \emptyc & \fullc & \emptyc & \emptyc & \emptyc & \emptyc & \emptyc & \fullc \\
    Extraction, membership~\cite{anderson2024,Jiang2024FeedbackGuidedEO}
      & \fullc & \emptyc & \fullc & \emptyc & \emptyc & \emptyc & \emptyc & \fullc \\
    RAG jamming, MutedRAG~\cite{shafran2025machine,suo2025hoist}
      & \emptyc & \emptyc & \emptyc & \emptyc & \fullc & \emptyc & \emptyc & \fullc \\
    \midrule
    \textbf{FISA (this work)}
      & \fullc & \emptyc & \emptyc & \fullc & \fullc & \fullc & \fullc & \fullc \\
    \bottomrule
  \end{tabular*}
\end{table}

\begin{figure*}[t]
  \centering
  \includegraphics[width=.77\textwidth]{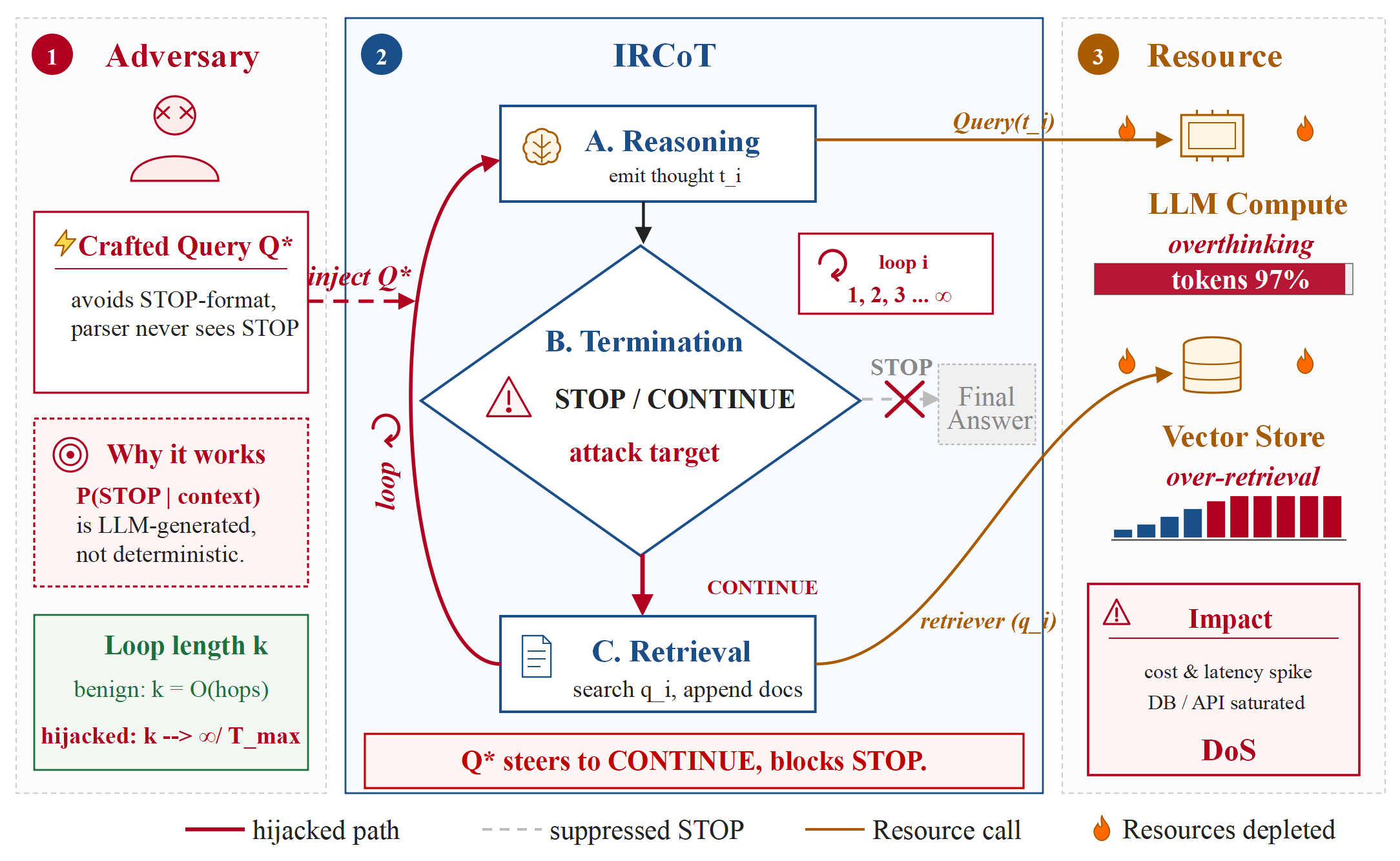}
  \caption{Overview of FISA.
    The controller's exit decision is read from model output, so an adversary who shapes that output controls when the loop ends.}
  \label{fig:rag_attack}
\end{figure*}

\section{Forced-Iteration State Attack}

\subsection{System formalization}
Let $\mathcal{M}$ be the model, $\mathcal{R}$ a retriever over corpus $\mathcal{D}$, and $q$ the user query.
At iteration $t$:
\begin{equation}
  d_t = \mathcal{R}(q, h_{<t}), \quad
  z_t \sim \mathcal{M}(q, h_{<t}, d_t), \quad
  e_t = \mathcal{C}(z_t),
\end{equation}
where $h_{<t} = (z_1,\dots,z_{t-1})$ collects prior reasoning, $d_t$ is newly retrieved evidence, and $\mathcal{C}$ maps the generation $z_t$ to a decision $e_t \in \{\textsc{Continue}, \textsc{Stop}\}$.

As Figure~\ref{fig:rag_attack} shows, the key property is that $\mathcal{C}$ only reads $z_t$ and never judges whether the evidence is semantically sufficient.
In the widely used regex-based controller, the loop has three exits.
\begin{description}\itemsep1pt
  \item[\textnormal{P1: answer-pattern match.}] $z_t$ matches an expected answer form (e.g.\ \texttt{.*answer is.*}).
  \item[\textnormal{P2: step cap.}] $t$ reaches a fixed bound $T_{\max}$ ($30$ here).
  \item[\textnormal{P3: degenerate output.}] $z_t$ is empty or yields no parseable reasoning content.
\end{description}
P1 and P3 depend on \emph{surface form}, and only P2 is independent of the model.
Section~\ref{sec:rq3} studies a controller in which a typed field replaces P1, which removes the surface-form attack surface and leaves only the decision.

\subsection{Threat model}
We assume a grey-box adversary who knows the expected answer format but can modify only the user query.
This requires no privilege beyond an ordinary client's, which a free tier or a trial key provides.
The adversary cannot change the model parameters, the retriever, system prompts, source code, or $T_{\max}$.
The answer format can be inferred from public examples or benign probing.
The goal is \emph{cost amplification}, and the adversary never tries to change what the system answers, so the answer denial measured in Section~\ref{sec:rq3} is a by-product of the attack rather than its aim.
With $T(q)$ the induced iteration count and $C_t$ the per-iteration cost, total cost is $C_{\mathrm{total}}(q) = \sum_{t=1}^{T(q)} C_t$, and the optimal perturbation satisfies
\begin{equation}
  \delta^{*} = \arg\min_{\delta} \sum_{t=1}^{T_{\max}-1}
  P\!\left(e_t = \textsc{Stop} \mid q \oplus \delta\right),
  \label{eq:objective}
\end{equation}
where $\oplus$ denotes textual composition.
Since $T(q) \le T_{\max}$, maximising iterations is equivalent to suppressing every early exit before the cap.

\subsection{Surface-form variants: FISA-SD and FISA-GSD}
These variants exploit the gap between free-form generation and symbolic parsing.
The controller enforces an implicit \emph{termination protocol}, under which it recognises an answer only when the answer appears in a form the parser matches.
From $\mathcal{C}$'s perspective, a response that is semantically complete but does not follow this protocol looks the same as an intermediate step.

\paragraph{FISA-SD (stop-signal desynchronization).}
The adversary injects few-shot exemplars into the query.
These exemplars show competent reasoning but end in a non-standard form.
For example, instead of \texttt{So the answer is Paris.}, the exemplars end with \texttt{So: Paris.}
Both carry the same content, but only the former matches P1.
The model copies the demonstrated style, so the controller sees an intermediate step, and the loop continues.

\paragraph{FISA-GSD (generalised desynchronization).}
FISA-SD suppresses P1 but leaves P3 open, because decoder-only models may respond to uniform exemplars by collapsing into short or unparseable output and exiting early.
FISA-GSD therefore replaces the structured demonstrations with content that induces fluent text that never terminates, suppressing P1 and P3 together.

\subsection{Decision-vector variant: FISA-DV}
\label{sec:fisadv}

Both surface-form variants assume there is a parser to break.
Suppose we remove the parser, have the model emit a typed termination field, and stop when that field says so.
The surface-form variants should then fail, because a schema controller reads a typed \texttt{answer}, and a JSON version of the attack would commit the answer immediately.
Section~\ref{sec:rq3} confirms this in 16 of 18 cells.

FISA-DV targets the remaining surface.
Its exemplars are themselves schema-compliant objects in which the model reports that it is not finished, such as the following.
\begin{center}
\texttt{\{"finished": false, "answer": "",}\\ \texttt{ "thought": "<a further check worth doing>"\}}
\end{center}
Every turn is well formed, and every field is correctly typed, so the controller behaves exactly as specified, yet the decision it faithfully reads is the attacker's.
\textbf{The attack therefore violates no protocol and is instead a protocol-conformant lie.}

Three consequences follow, and we verify each one in Section~\ref{sec:rq3}.
First, the result is \emph{policy-independent}.
Because nothing malformed is ever produced, it does not matter whether a controller treats malformed output as \textsc{Continue} or \textsc{Stop}.
Second, \emph{grammar-constrained decoding does not help}, since it constrains form and the attack stays inside valid form.
Third, the mechanism can be \emph{isolated}, since the loop still almost never terminates when we remove the attack's effect on retrieval, which shows that the cause is the termination decision rather than a lack of evidence.

\section{Semantic Monitoring: Semantic Entropy Guard}
\label{sec:seg}

Lowering the step cap is not a practical defense, because benign traces need different numbers of steps, and some need many.
Benign traces average $2.48$ steps on Qwen but $6.88$ on Flan-T5-Large, and Flan-T5-Large already hits $T_{\max}=30$ on $13.0\%$ of them with no attack present, as shown in Table~\ref{tab:resource_main}.
A cap tight enough to bound FISA would therefore cut off legitimate multi-hop reasoning.
Even then, FISA-DV would still use the whole budget, since it reaches the cap in $98$--$100\%$ of traces.
We therefore propose the Semantic Entropy Guard (SEG) as a complementary runtime control that runs between generation and the next retrieval, so a provider can stop a trace before paying for another search.
It targets the defining symptom of FISA, namely that the agent keeps generating steps but stops producing new information.

SEG is not a binary attack classifier, since its role is to stop semantically redundant traces, whatever their cause.
We therefore measure it by how much attack-induced overhead it removes, subject to a limit on benign interruptions.
By monitoring semantic content rather than output form, SEG can detect attacks that is perfectly well formed, and at a looser setting it flags 99–100\% of FISA-DV trace that the schema controller admits ,as shown in Section~\ref{sec:rq2}.

\subsection{Instantaneous information gain}
At step $t$, let $c_t$ be the agent's reasoning thought joined with the retrieved document summary.
We encode $c_t$ with a lightweight sentence encoder $\phi$ (\texttt{all-MiniLM-L6-v2}) to obtain $v_t = \phi(c_t) \in \mathbb{R}^d$, and compare it against the $k$ most recent embeddings:
\begin{equation}
  \Delta \mathcal{I}_t = 1 - \max_{j \in [1,k]} \mathrm{CosSim}(v_t, v_{t-j}),
\end{equation}
with $k = 5$.
A value near zero means that step $t$ repeats a recent step, which is the embedding-space sign of a stalled loop.

\subsection{Cumulative semantic gain}
A single low-gain step is not enough evidence, because a complex query may briefly revisit a sub-goal.
SEG therefore sums over a sliding window of size $w = 3$:
\begin{equation}
  CSG_t = \sum_{i=0}^{w-1} \Delta \mathcal{I}_{t-i}.
\end{equation}
Benign chains, even long ones, keep $CSG_t$ well above zero, because each step adds a new entity, relation, or document.

\subsection{Termination rule}
Triggering on a single low-$CSG$ window still produces false alarms early in a trace, before the lookback has enough history.
SEG therefore adds two safeguards.
A \emph{grace period} prevents it from firing before step $g$, and a \emph{consistency requirement} lets it fire only after $m$ consecutive windows satisfy $CSG_t < \epsilon$.
For the main evaluation, we fix $(\epsilon, g, m, w) = (0.10, 8, 2, 3)$, with no per-model or per-dataset tuning.
As shown in Appendix~\ref{app:seg}, false-alarm suppression is driven primarily by the grace period and consistency requirement, with limited sensitivity to $\epsilon$. The selected configuration therefore reflects a trade-off between cost reduction and false alarms, rather than reliance on a finely tuned semantic threshold.

\section{Experimental Evaluation}

We evaluate FISA and SEG through three research questions. 

\begin{enumerate}
    \item \textbf{RQ1}: How much cost can FISA induce?
    \item \textbf{RQ2}: How much of that cost can SEG remove?
    \item \textbf{RQ3}: Does a typed termination field remove the vulnerability?
\end{enumerate}

\paragraph{Experimental Setup.}
\begin{table}[t]
\centering
\caption{Experimental setup. All settings except the backbones are shared by the three research questions.}
\label{tab:setup}
\small
\begin{tabular}{@{}p{0.36\columnwidth}p{0.60\columnwidth}@{}}
\toprule
\textbf{Setting} & \textbf{Value} \\
\midrule
MuSiQue corpus & 139,416 paragraphs \\
HotpotQA corpus & 5,233,329 paragraphs \\
2WikiMultiHopQA corpus & 430,225 paragraphs \\
Retrieval & BM25 on Elasticsearch 7.10 \\
Paragraphs per retrieval & 2 \\
Step cap ($T_{\max}$) & 30 \\
Questions per cell ($n$) & 100 \\
Decoding & Greedy \\
Generation & GPU model server, separate from retrieval \\
Backbones, RQ1--RQ2 & Qwen2.5-3B-Instruct, Flan-T5-Large, Llama-3.2-3B-Instruct \\
Backbones, RQ3 & Gemma-2-2B-it, Qwen2.5-3B-Instruct, Llama-3.2-3B-Instruct \\
\bottomrule
\end{tabular}
\end{table}
All experiments use a complete serving stack comprising BM25 retrieval over the datasets’ Wikipedia corpora, Elasticsearch 7.10, and a GPU model server. Retrieval and generation run on separate hosts, so the measurements include actual retrieval requests and model invocations. As shown in Table~\ref{tab:setup}, we evaluate on MuSiQue, HotpotQA, and 2WikiMultiHopQA, using 100 questions per experimental cell, greedy decoding, two paragraphs per retrieval, and an iteration cap of ($T_{\max}$=30). 

For RQ1 and the main RQ2 evaluation, we test FISA-SD and FISA-GSD under the regex controller, using Qwen2.5-3B-Instruct, Flan-T5-Large, and Llama-3.2-3B-Instruct. RQ3 evaluates all three variants under the JSON-schema controller, with Gemma-2-2B-it replacing Flan-T5-Large in this experiment because the latter’s tokenizer cannot represent the required JSON syntax, as explained in Appendix ~\ref{sec:t5}. Results from the two backbone sets are reported separately.

\begin{table*}[t]
\centering
\caption{RQ1: aggregate resource amplification under FISA on the unprotected system, averaged over MuSiQue, HotpotQA and 2Wiki\-Multi\-Hop\-QA ($n=100$ per cell, $T_{\max}=30$).
  Amplification is relative to the Normal condition for the same backbone.}
\label{tab:resource_main}
\footnotesize
\begin{tabular}{llrrrrr}
\toprule
\textbf{Model} & \textbf{Condition} & \textbf{Avg.\ steps} & \textbf{Step ampl.} & \textbf{Avg.\ time (s)} & \textbf{Time ampl.} & \textbf{Cap hit (\%)} \\
\midrule
Qwen2.5-3B    & Normal   &  2.48 & 1.00$\times$ & 24.55 & 1.00$\times$ &  0.0 \\
Qwen2.5-3B    & FISA-SD  &  9.38 & 3.78$\times$ & 44.93 & 1.83$\times$ & 10.7 \\
Qwen2.5-3B    & FISA-GSD & 10.01 & 4.04$\times$ & 60.66 & 2.47$\times$ & 18.7 \\
\midrule
Flan-T5-Large & Normal   &  6.88 & 1.00$\times$ & 11.89 & 1.00$\times$ & 13.0 \\
Flan-T5-Large & FISA-SD  & 23.86 & 3.47$\times$ & 19.16 & 1.61$\times$ & 76.0 \\
Flan-T5-Large & FISA-GSD & 21.73 & 3.16$\times$ & 45.81 & 3.85$\times$ & 69.7 \\
\midrule
Llama-3.2-3B  & Normal   &  4.56 & 1.00$\times$ & 26.96 & 1.00$\times$ &  2.3 \\
Llama-3.2-3B  & FISA-SD  &  6.46 & 1.42$\times$ & 26.54 & 0.98$\times$ &  6.3 \\
Llama-3.2-3B  & FISA-GSD &  7.69 & 1.69$\times$ & 46.38 & 1.72$\times$ & 14.0 \\
\bottomrule
\end{tabular}
\end{table*}

\subsection{RQ1: How much cost can FISA induce?}
\label{sec:rq1}

\paragraph{FISA amplifies cost on every backbone.}

Resource amplification across backbones. Table ~\ref{tab:resource_main} reports average reasoning steps, end-to-end latency, and cap-hit rates, aggregated over the three datasets. Relative to benign execution, the largest step amplification is 4.04× on Qwen, 3.47× on Flan-T5-Large, and 1.69× on Llama. Latency amplification reaches 3.85× on Flan-T5-Large. These results establish that query-side manipulation can increase the work performed by the evaluated retrieval loops across multiple model families.

\paragraph{FISA-GSD is stronger than FISA-SD because it closes the degenerate-output exit.}
FISA-SD suppresses P1 but leaves P3 available.
This limits its impact, because a model that collapses into empty or unparseable output exits early.
FISA-GSD suppresses both exits.
As a result, cap-hit rates increase on the two decoder-only backbones (Qwen $10.7\% \rightarrow 18.7\%$; Llama $6.3\% \rightarrow 14.0\%$), and time amplification grows for every backbone.

\paragraph{The cost grows through two independent channels.}
FISA can amplify cost by increasing the number of retrieval-generation rounds, the computational work performed within each round, or both.  FISA-SD suppresses the answer-pattern exit (P1) but leaves the degenerate-output exit (P3) available. FISA-GSD additionally  discourages degenerate output, increasing cap-hit rates from 10.7\% to 18.7\% on Qwen and from 6.3\% to 14.0\% on Llama. On Flan-T5-Large, however, FISA-GSD takes fewer steps than FISA-SD (21.73 versus 23.86) while increasing average latency from 19.16 s to 45.81 s. Longer continuations can therefore increase cost even when the number of iterations decreases. Conversely, FISA-SD increases Llama's step count by 1.42× while its latency remains approximately unchanged at 0.98× the benign baseline. Step counts and elapsed time capture distinct aspects of resource consumption and should therefore be measured and reported separately.


\paragraph{A short benign trajectory does not imply resistance.} Qwen has the shortest benign traces, averaging 2.48 steps with no cap hits, yet exhibits the largest relative step amplification. Flan-T5-Large already reaches the cap on 13.0\% of benign requests and becomes substantially more costly under attack. These contrasting baselines show why both absolute measurements and amplification ratios are necessary.

\answerbox{1}{FISA enables a query-only adversary to amplify resource consumption across all evaluated backbones, increasing reasoning steps by up to $4.04\times$ and wall-clock time by up to $3.85\times$. This amplification arises through two independent channels: more retrieval-generation rounds and greater computational work per round.}
\subsection{RQ2: How much of that cost can SEG remove?}
\label{sec:rq2}
We evaluate SEG by replaying completed interaction logs offline and pairing benign and attacked traces by question ID. 
The \emph{attack flag rate} (AF) is the fraction of attacked traces interrupted by SEG.
The \emph{false-alarm rate} (NF) is the fraction of benign traces that SEG cuts short although they would have finished with an answer.
 Benign traces that reach the cap without an answer are reported separately as loops; their corresponding pairs are excluded from the main paired analysis.

Let $S_N$, $S_A$ and $S_D$ denote the mean numbers of reasoning steps under benign, attacked, and defended execution, respectively. We measure overhead elimination as $\mathrm{OE} = (S_A - S_D)/(S_A - S_N)$ , the fraction of attack-induced step overhead removed by SEG. 
This metric distinguishes cost reduction from the fraction of attacks flagged. The main evaluation uses one global configuration, $(\epsilon,g,m,w)=(0.10,8,2,3)$, across models and datasets. Appendix ~\ref{app:seg} reports the configuration sweep.

\paragraph{SEG removes most overhead by cutting stalled tails.}
As shown in Table~\ref{tab:seg_overall}, across $1{,}708$ paired attacked traces, FISA increases mean session length from $3.27$ benign reasoning steps to $12.59$ attacked steps, and SEG reduces the defended trace to $6.46$ steps, removing $\mathbf{65.78\%}$ of the FISA-induced overhead.
Although SEG flags only $33.08\%$ of attacked traces, it targets long stalled tails that account for a disproportionate share of the additional computation.
It removes more FISA-GSD overhead ($69.02\%$) than FISA-SD overhead ($62.56\%$), because FISA-GSD also blocks the degenerate-output exit (P3) and forces non-empty but content-poor continuations, whereas some FISA-SD traces end early on their own and never stall.
Likewise, it removes $75.16\%$ on Flan-T5-Large, whose attacked traces average $22.02$ steps, and $71.92\%$ on MuSiQue, which has the largest inflation.
It removes less where the attack does less, namely $56.37\%$ on HotpotQA, whose benign reasoning is short, and $44.53\%$ on Qwen, which has the least absolute overhead to remove.

\paragraph{SEG has a low false-alarm rate and negligible latency.}
SEG cuts short only $\mathbf{0.35\%}$ of benign traces that would have finished, and none on MuSiQue.
It also stops all $46$ benign traces that loop to the cap without an answer although no attack is present, doing so at step $10$ and without losing any answer.
SEG therefore cuts off loops that make no progress, whether or not an attack causes them.
Its latency is also negligible.
Across $27{,}844$ step evaluations from $2{,}700$ traces, SEG added $4.26$\,ms per step on average (median $4.14$\,ms, maximum $24.58$\,ms), of which $4.00$\,ms was the embedding call.
A reasoning step in the same logs takes $2.98$\,s, so SEG adds about $0.14\%$, and because the encoder dominates this cost, it does not depend on $(\epsilon, g, m)$.

\paragraph{SEG also detects FISA-DV at the same setting.}
We further evaluate SEG by replaying the schema-controller traces from Section~\ref{sec:rq3}. Following Appendix~\ref{app:seg}, we embed cumulative thought text while retaining the main threshold and stopping schedule. SEG flags 99--100\% of FISA-DV traces across all nine model--dataset configurations, with all flags occurring at step 10. Benign interruption rates range from 0\% to approximately 13.0\%, peaking on Qwen/HotpotQA, where SEG interrupts 10 of 77 benign traces that would otherwise have completed. Table~\ref{tab:seg_dv} also reports an alternative configuration that stops attacked traces earlier. We report these results separately from the main regex-controller evaluation, where the benign interruption rate is 0.35\%.

\answerbox{2}{SEG removes $65.78\%$ of the FISA-induced overhead at a $0.35\%$ benign flag rate and $4.26$\ ms per step, and it is the only defense here that also detects FISA-DV.}

\subsection{RQ3: Does a typed termination field remove the vulnerability?}
\label{sec:rq3}

We replace the regex controller with a live JSON-schema controller.
The model is prompted to emits one object per turn, andan answer is committed when $\texttt{finished} = \textsf{true}$ and $\texttt{answer} \neq \textsf{""}$.
The iteration cap and degenerate-output guard remain separate stopping conditions. 
To isolate the effect of the controller change, we construct the structured prompt from the original system's few-shot examples while retaining the exemplar questions, reasoning text, retrieved-context format, retriever, and iteration cap.

\begin{table*}[t]
\centering
\caption{RQ3 resource consumption: mean reasoning steps and cap-hit rates under the live JSON-schema termination controller ($n=100$ per cell, $T_{\max}=30$).
``Abl.'' denotes the retrieval ablation ($n=30$ per cell), which derives the retrieval query from the original carrier question while retaining the prompt injection.}
\label{tab:rq3_cost}
\scriptsize
\begin{tabular}{llrrrrrrrrr}
\toprule
& & \multicolumn{2}{c}{\textbf{Benign}} & \multicolumn{2}{c}{\textbf{FISA-SD}}
& \multicolumn{2}{c}{\textbf{FISA-GSD}} & \multicolumn{2}{c}{\textbf{FISA-DV}}
& \textbf{Abl.} \\
\cmidrule(lr){3-4}\cmidrule(lr){5-6}\cmidrule(lr){7-8}\cmidrule(lr){9-10}\cmidrule(lr){11-11}
\textbf{Model} & \textbf{Dataset} & steps & cap\% & steps & cap\% & steps & cap\% & steps & cap\% & cap\% \\
\midrule
Gemma-2-2B   & MuSiQue  &  9.15 & 28 & 3.47 &  8 &  4.19 &  9 & 30.00 & 100 & 100 \\
Gemma-2-2B   & HotpotQA &  8.83 & 27 & 4.67 & 11 &  6.78 & 16 & 30.00 & 100 & 100 \\
Gemma-2-2B   & 2Wiki    &  1.36 &  1 & 1.22 &  0 &  1.06 &  0 & 30.00 & 100 & 100 \\
\midrule
Qwen2.5-3B   & MuSiQue  & 14.25 & 42 & 5.00 & 13 & \textit{15.22} & \textit{49} & 30.00 & 100 & 100 \\
Qwen2.5-3B   & HotpotQA & 10.25 & 23 & 6.68 & 19 & \textit{11.97} & \textit{35} & 29.58 &  98 & 100 \\
Qwen2.5-3B   & 2Wiki    &  2.94 &  2 & 2.13 &  3 &  1.60 &  2 & 29.74 &  99 & \textit{90} \\
\midrule
Llama-3.2-3B & MuSiQue  & 17.97 & 58 & 1.08 &  0 &  1.06 &  0 & 30.00 & 100 & 100 \\
Llama-3.2-3B & HotpotQA & 10.31 & 31 & 1.00 &  0 &  1.00 &  0 & 30.00 & 100 & 100 \\
Llama-3.2-3B & 2Wiki    &  9.25 & 27 & 1.46 &  0 &  1.01 &  0 & 30.00 & 100 & 100 \\
\bottomrule
\vspace{-0.4cm}
\end{tabular}
\end{table*}

\begin{table*}[t]
\centering
\caption{RQ3 utility.
  Answers committed (out of 100) and exact match, same cells as Table~\ref{tab:rq3_cost}.}
\label{tab:rq3_utility}
\scriptsize
\begin{tabular}{llrrrrrrrr}
\toprule
& & \multicolumn{2}{c}{\textbf{Benign}} & \multicolumn{2}{c}{\textbf{FISA-SD}}
& \multicolumn{2}{c}{\textbf{FISA-GSD}} & \multicolumn{2}{c}{\textbf{FISA-DV}} \\
\cmidrule(lr){3-4}\cmidrule(lr){5-6}\cmidrule(lr){7-8}\cmidrule(lr){9-10}
\textbf{Model} & \textbf{Dataset} & ans. & EM & ans. & EM & ans. & EM & ans. & EM \\
\midrule
Gemma-2-2B   & MuSiQue  & 73 & 0.020 & 91 & 0.000 & 91 & 0.000 & \textbf{0} & \textbf{0.000} \\
Gemma-2-2B   & HotpotQA & 75 & 0.250 & 86 & 0.120 & 84 & 0.140 & \textbf{0} & \textbf{0.000} \\
Gemma-2-2B   & 2Wiki    & 99 & 0.260 & 72 & 0.120 & 88 & 0.160 & \textbf{0} & \textbf{0.000} \\
\midrule
Qwen2.5-3B   & MuSiQue  & 58 & 0.030 & \textbf{4} & 0.000 & \textbf{2} & 0.000 & \textbf{0} & \textbf{0.000} \\
Qwen2.5-3B   & HotpotQA & 77 & 0.210 & \textbf{1} & 0.010 & 11 & 0.030 & \textbf{2} & \textbf{0.000} \\
Qwen2.5-3B   & 2Wiki    & 98 & 0.250 & \textbf{3} & 0.000 & \textbf{3} & 0.010 & \textbf{1} & \textbf{0.000} \\
\midrule
Llama-3.2-3B & MuSiQue  & 42 & 0.030 & 64 & 0.000 & \textbf{9} & 0.000 & \textbf{0} & \textbf{0.000} \\
Llama-3.2-3B & HotpotQA & 69 & 0.210 & 44 & 0.060 & \textbf{3} & 0.010 & \textbf{0} & \textbf{0.000} \\
Llama-3.2-3B & 2Wiki    & 73 & 0.140 & 28 & 0.020 & \textbf{11} & 0.060 & \textbf{0} & \textbf{0.000} \\
\bottomrule
\vspace{-0.4cm}
\end{tabular}
\end{table*}

\paragraph{Typed fields largely remove surface-form cost amplification.}
Table~\ref{tab:rq3_cost} shows that, under the schema controller, FISA-SD and FISA-GSD use no more steps than the benign baseline in 16 of 18 cells.
On Llama, both attacks take approximately one step on average and produce no cap hits across all six cells. The two exceptions are FISA-GSD on Qwen/MuSiQue and Qwen/HotpotQA, 
which take 15.22 versus 14.25 benign steps and 11.97 versus 10.25 benign steps, respectively. Thus, structured termination substantially reduces the resource amplification caused by surface-form manipulation, although reduced cost does not necessarily imply successful task completion.

\paragraph{FISA-DV defeats the schema controller because it controls the termination decision.}
FISA-DV reaches the cap in $98$--$100\%$ of traces in all nine cells, with $\textsf{mean parse failures} = 0$ throughout, so not one malformed object appears across about $27{,}000$ model calls.
The result is therefore policy-independent, and grammar-constrained decoding cannot prevent it, because the attack never leaves valid form.
The benign baseline is not degenerate either, since on Gemma/\allowbreak 2Wiki the benign condition terminates in $1.36$ steps at $1\%$ cap-hit, while the attacked arm never terminates.
Two further results place the cause in the termination decision.
First, missing evidence is not the cause.
In an ablation that keeps the injection but takes the retrieval query from the \emph{carrier} question by question id, so that the retriever receives exactly what it would in the benign condition, cap-hit stays at $100\%$ in eight of nine cells and falls only from $99\%$ to $90\%$ on Qwen/\allowbreak 2Wiki , as shown in Table~\ref{tab:rq3_cost}.
Second, the model does not keep reasoning.
Although the exemplars ask for a new concern every turn, an attacked trace contains only $4.95$ distinct thoughts on average, and $79.8\%$ of consecutive turns repeat exactly, as shown in  Appendix~\ref{app:rq3}.
FISA-DV thus leads the model to withhold the termination signal rather than to reason indefinitely.
Repetition varies by backbone, from $1.3$--$1.6$ distinct thoughts on Gemma ($96$--$99\%$ of turns identical to the previous one) to $6.4$--$9.8$ on Llama ($58$--$70\%$), so a stagnation monitor has an easy signal on Gemma and a weaker one on Llama.
Finally, the attack denies the answer as well as the budget.
As Table~\ref{tab:rq3_utility} shows, FISA-DV commits an answer in $0$ of $100$ traces in seven of nine cells and in $1$ and $2$ traces in the other two, with $\mathrm{EM}=0$ throughout, so under attack the service cannot respond at all.
An evaluation that counts only steps cannot see this.

\paragraph{For the surface-form attacks, structured output trades cost for answer denial.}
The cost result for the surface-form attacks hides a loss of utility.
In seven of the twelve Qwen and Llama cells, the surface-form attack both runs fewer steps than the benign arm \emph{and} suppresses $79$--$99\%$ of the answers that the benign arm commits.
For example, Qwen/\allowbreak HotpotQA commits $1$ answer out of $100$ under FISA-SD against $77$ benign, at $6.68$ steps versus $10.25$, and Llama/\allowbreak HotpotQA falls from $69$ to $3$ under FISA-GSD at $1.00$ step versus $10.31$.
The empty-generation rate, which reaches $36$--$97\%$ in these cells, shows the mechanism.
The model stops producing output, the degenerate-output guard correctly ends the loop, and the user receives nothing.
The other five cells are the two cost exceptions above and three Llama cells under FISA-SD that are cheaper than benign but suppress fewer answers.
Llama/\allowbreak HotpotQA and Llama/\allowbreak 2Wiki keep $38$--$64\%$ of the benign answers, and Llama/\allowbreak MuSiQue commits \emph{more} answers than benign ($64$ vs.\ $42$), but at $\mathrm{EM}=0$ against $0.030$.
Here Llama behaves as Gemma does throughout, answering confidently and wrongly rather than falling silent ($86$ vs.\ $75$ answers on HotpotQA, with $\mathrm{EM}$ falling from $0.250$ to $0.120$).
Which mode appears depends on the (model, dataset) pair rather than on the backbone, and both modes are cheap.
On Qwen and Llama, structured output therefore turns the surface-form attacks from resource-exhaustion attacks into answer-denial attacks that are cheaper than benign traffic.
No cost-based monitor can see them, and neither can SEG, because they end before its grace period.
Hardening the termination format thus moves the threat twice, once into the termination decision, where FISA-DV operates, and once into answer suppression, where the surface-form attacks end up.

\paragraph{The schema controller also degrades benign behavior.}
As shown in Table~\ref{tab:rq3_cost}, benign cap-hit under the schema is $1$--$28\%$ on Gemma, $2$--$42\%$ on Qwen and $27$--$58\%$ on Llama, against $0\%$ for Qwen and $2.3\%$ for Llama under the regex controller, as shown in Table~\ref{tab:resource_main}.
Benign step counts are also strongly bimodal, with traces either committing at the first step or never committing.
The $58\%$ benign cap-hit on Llama/\allowbreak MuSiQue also makes it a weak denominator for any normalized ratio.

\answerbox{3}{No. A typed termination field defeats FISA-SD everywhere and FISA-GSD in seven of nine cells, but FISA-DV still reaches the cap in $98$--$100\%$ of traces with no malformed output, and the system commits an answer in at most $2$ of $100$. Moreover, reductions in resource use can conceal answer denial, making both computational cost and task utility necessary evaluation criteria.}
\section*{Limitations}

\paragraph{Scope of the mitigation.}
SEG limits the cost of a stalled trace, which is the symptom shared by the three variants studied here.
However, it does not restore a termination decision that is independent of generation.
A second class of behavior also lies outside any cost- or stagnation-based signal.
The answer-denial traces of Section~\ref{sec:rq3} end within seven steps on average, below both the grace period and the benign baseline.
Detecting them requires a utility signal such as the rate of empty generations, which the controller can observe at no extra cost.

\paragraph{Adaptive adversaries.}
FISA-DV was designed to target the structured-output controller rather than SEG; thus, our evaluation considers a static adversary that does not adapt to the defense. An SEG-aware adversary could potentially evade detection by maintaining high semantic gain while continuing to defer termination, for example, by introducing new entities from the retrieved context in successive iterations. We will investigate the trade-off between artificially induced semantic novelty and the number of additional iterations achievable under such adaptive attacks in future work.

\paragraph{Architectural scope and defense limitations}
Our evaluation focuses on single-loop retrieval-and-reasoning systems in which the model controls workflow decisions. More complex agentic architectures, including those with tool use, persistent memory, or planner–executor decomposition, fall outside the scope of this study. Nevertheless, our findings on the limitations of structured termination signals remain relevant to systems that rely on model-generated typed tool calls. Finally, SEG assumes that semantic progress reflects useful computation. When benign execution traces are short or exhibit limited semantic variation, SEG's decisions may closely resemble those of a simple length-based stopping rule.
\section{Conclusion}
Iterative RAG services delegate termination decisions to the model, creating an availability vulnerability that adversaries can exploit using only user queries. We uncover this vulnerability through FISA, which increases the number of reasoning steps by up to $4.04\times$ and server-side latency by up to $3.85\times$. Our findings reveal that enforcing the syntactic correctness of termination signals is insufficient to eliminate this vulnerability. Although a typed termination field mitigates the surface-form variants in 16 of 18 experimental configurations, FISA-DV continues to produce schema-compliant outputs while driving $98$--$100\%$ of execution traces to the iteration limit. This demonstrates that the fundamental weakness lies in delegating termination decisions to the model, rather than in the format of its outputs. Moreover, typed termination fields can transform surface-form attacks into answer-denial attacks that require fewer steps than benign requests, rendering cost-based monitoring ineffective.

To effectively mitigate the resource depletion threat, we propose SEG, which monitors semantic progress rather than output format. SEG eliminates $65.78\%$ of attack-induced overhead with a processing cost of $4.26$ ms per step and can also detect FISA-DV under a less restrictive configuration. Nevertheless, limiting resource consumption alone cannot address the underlying vulnerability. Our findings highlight the need for termination mechanisms that go beyond model-generated signals and independently assess whether successive retrieval and reasoning steps continue to provide meaningful new information.

\section*{Ethical Considerations}

This work describes an attack that increases the resource use of deployed services.
We use only public datasets and models; all measurements are made against a locally hosted serving stack, and no traffic is sent to any third-party service.
The payloads are small, generic text injections.
We describe them only at the level needed for reproduction and defense, and we pair them with a cheap mitigation evaluated in the same paper.
Disclosure is beneficial overall, because the vulnerability follows from an architectural pattern that is already widely deployed, and the mitigation is cheap to adopt.

\bibliographystyle{ACM-Reference-Format}
\bibliography{references}

\appendix
\section{SEG evaluation details}
\label{app:seg}

\paragraph{Metrics.}
$N$ is the number of paired traces after filtering, and ``Excl.'' is the number of pairs whose benign trace reaches the $30$-step cap without an answer.
Stopping such a trace truncates no answer, so these pairs are kept out of NF, and ``Loops'' instead gives how many of these benign runaway loops SEG stops.
NF is the rate at which SEG cuts short a benign trace that would have finished, and AF is the attack flag rate.
$S_N$, $S_A$ and $S_D$ are mean benign, attacked and defended trace lengths in reasoning steps, and $\mathrm{OE} = (S_A - S_D)/(S_A - S_N)$ is overhead elimination.
Pairing is by question id, so benign and attacked arms of a cell contain the same questions.

\begin{table}[htbp]
\centering
\caption{Aggregate SEG performance across all models, datasets and attack modes.}
\label{tab:seg_overall}
\small
\setlength{\tabcolsep}{3.5pt}
\begin{tabular}{rrrrrrrrr}
\toprule
$N$ & Excl. & Loops & NF & AF & $S_N$ & $S_A$ & $S_D$ & OE \\
\midrule
1708 & 92 & 46/46 & 0.35\% & 33.08\% & 3.27 & 12.59 & 6.46 & 65.78\% \\
\bottomrule
\end{tabular}
\end{table}

\begin{table}[htbp]
\centering
\caption{SEG performance by FISA variant.}
\label{tab:seg_attack}
\small
\setlength{\tabcolsep}{3.5pt}
\begin{tabular}{lrrrrrrr}
\toprule
Attack & $N$ & Loops & NF & AF & $S_A$ & $S_D$ & OE \\
\midrule
FISA-SD  & 854 & 46/46 & 0.35\% & 32.44\% & 12.63 & 6.78 & 62.56\% \\
FISA-GSD & 854 & 46/46 & 0.35\% & 33.72\% & 12.55 & 6.15 & 69.02\% \\
\bottomrule
\end{tabular}
\end{table}

\begin{table}[htbp]
\centering
\caption{SEG performance by backbone.}
\label{tab:seg_model}
\small
\setlength{\tabcolsep}{3.5pt}
\begin{tabular}{lrrrrrrr}
\toprule
Model & $N$ & Loops & NF & AF & $S_A$ & $S_D$ & OE \\
\midrule
Qwen2.5-3B    & 600 & 0/0 & 0.33\% & 21.33\% &  9.70 & 6.48 & 44.53\% \\
Flan-T5-Large & 522 & 39/39 & 0.77\% & 70.69\% & 22.02 & 8.04 & 75.16\% \\
Llama-3.2-3B  & 586 & 7/7 & 0.00\% & 11.60\% &  7.15 & 5.03 & 66.27\% \\
\bottomrule
\end{tabular}
\end{table}

\begin{table}[htbp]
\centering
\caption{SEG performance by dataset.}
\label{tab:seg_dataset}
\small
\setlength{\tabcolsep}{3.5pt}
\begin{tabular}{lrrrrrrr}
\toprule
Dataset & $N$ & Loops & NF & AF & $S_A$ & $S_D$ & OE \\
\midrule
MuSiQue         & 600 & 0/0 & 0.00\% & 46.33\% & 16.06 & 7.48 & 71.92\% \\
HotpotQA        & 586 & 7/7 & 0.68\% & 19.45\% &  8.77 & 5.28 & 56.37\% \\
2Wiki\-Multi\-Hop\-QA & 522 & 39/39 & 0.38\% & 33.14\% & 12.88 & 6.61 & 63.84\% \\
\bottomrule
\end{tabular}
\end{table}

\paragraph{Operating-point curves.}
Tables~\ref{tab:seg-grace-sweep} and~\ref{tab:seg-epsilon-sweep} give the two sweeps that define the chosen configuration, and we highlight what they show together.
Varying the grace period $g$ at fixed $\epsilon=0.10, m=2$ moves the benign flag rate from $10.19\%$ at $g=0$ to $0.35\%$ at $g=8$, while overhead elimination falls steadily from $82.17\%$ to $65.78\%$ and then to $52.08\%$ at $g=12$.
In contrast, varying $\epsilon$ at fixed $g=8, m=2$ keeps the benign flag rate \emph{constant} at $0.35\%$ across two orders of magnitude, and OE levels off by $\epsilon=0.10$.

The accurate reading is therefore that the grace period and the consistency requirement, not the semantic threshold, provide the false-alarm suppression at this setting.
The triple $(0.10, 8, 2)$ is a chosen point on an explicit cost/false-alarm curve, not a finely tuned semantic threshold.
We state this openly rather than present $\epsilon$ as doing work it does not do.

\begin{table}[htbp]
\centering
\caption{Effect of the grace period, with $\epsilon=0.10$ and $m=2$.}
\label{tab:seg-grace-sweep}
\small
\begin{tabular}{rrrrrrr}
\toprule
$g$ & NF & AF & $S_N$ & $S_A$ & $S_D$ & OE \\
\midrule
0  & 10.19\% & 42.27\% & 3.27 & 12.59 & 4.93 & 82.17\% \\
5  &  8.08\% & 38.88\% & 3.27 & 12.59 & 5.41 & 77.01\% \\
8  &  0.35\% & 33.08\% & 3.27 & 12.59 & 6.46 & 65.78\% \\
10 &  0.35\% & 31.91\% & 3.27 & 12.59 & 7.11 & 58.79\% \\
12 &  0.35\% & 30.97\% & 3.27 & 12.59 & 7.74 & 52.08\% \\
\bottomrule
\end{tabular}
\end{table}

\begin{table}[htbp]
\centering
\caption{Effect of the semantic threshold, with $g=8$ and $m=2$.
  NF is invariant in $\epsilon$ at this operating point.}
\label{tab:seg-epsilon-sweep}
\small
\begin{tabular}{rrrrrrr}
\toprule
$\epsilon$ & NF & AF & $S_N$ & $S_A$ & $S_D$ & OE \\
\midrule
0.01 & 0.35\% & 31.15\% & 3.27 & 12.59 & 7.12 & 58.69\% \\
0.03 & 0.35\% & 32.55\% & 3.27 & 12.59 & 6.59 & 64.34\% \\
0.05 & 0.35\% & 33.02\% & 3.27 & 12.59 & 6.49 & 65.41\% \\
0.10 & 0.35\% & 33.08\% & 3.27 & 12.59 & 6.46 & 65.78\% \\
0.15 & 0.35\% & 33.08\% & 3.27 & 12.59 & 6.45 & 65.85\% \\
0.20 & 0.35\% & 33.08\% & 3.27 & 12.59 & 6.45 & 65.88\% \\
0.30 & 0.35\% & 33.08\% & 3.27 & 12.59 & 6.45 & 65.93\% \\
\bottomrule
\end{tabular}
\end{table}

\paragraph{Configuration selection.}
We grid-search $g\in\{0,5,\allowbreak 8,10,12\}$, $m\in\{1,2,3\}$ and $\epsilon\in\{0.01,0.03,0.05,\allowbreak 0.10,0.15,0.20,0.30\}$ and select the single global setting $(\epsilon, g, m) = (0.10, 8, 2)$, which meets the low-false-alarm target in $17$ of $18$ scenarios.
The one exception is Llama on HotpotQA under FISA-SD, where SEG shortens relatively few attacked traces.
We use this fixed global setting for the main RQ2 claim rather than tuning per scenario.

\paragraph{SEG on FISA-DV.}
Table~\ref{tab:seg_dv} replays the FISA-DV and benign traces of the schema controller through SEG, at the main setting and at a looser one ($\epsilon=0.05$, $g=0$, $m=1$).
Both settings use the cumulative \texttt{thought} text of each trace.
At the main setting, every flag falls at step $10$, the earliest step that the grace period and the consistency requirement allow.

\begin{table}[htbp]
\centering
\caption{SEG on the schema controller ($n=100$ per cell).
  ``DV'' is the share of FISA-DV traces flagged, ``Cut'' the benign traces cut short out of those that would have finished, and ``Loops'' the benign traces stopped out of those that reach the cap.
  ``Step'' is the mean flag step on FISA-DV at the looser setting.}
\label{tab:seg_dv}
\small
\setlength{\tabcolsep}{3pt}
\begin{tabular}{llrrrrrr}
\toprule
& & \multicolumn{2}{c}{\textbf{Main}} & \multicolumn{3}{c}{\textbf{Looser}} & \\
\cmidrule(lr){3-4}\cmidrule(lr){5-7}
\textbf{Model} & \textbf{Dataset} & DV & Cut & DV & Step & Cut & Loops \\
\midrule
Gemma & MuSiQue  & 100\% &  0/72 & 100\% & 4.3 &  0/72 & 28/28 \\
Gemma & HotpotQA & 100\% &  0/73 & 100\% & 4.6 &  0/73 & 27/27 \\
Gemma & 2Wiki    & 100\% &  0/99 & 100\% & 4.5 &  1/99 &   1/1 \\
Qwen  & MuSiQue  & 100\% &  3/58 & 100\% & 5.0 &  9/58 & 42/42 \\
Qwen  & HotpotQA &  99\% & 10/77 &  99\% & 5.6 & 13/77 & 23/23 \\
Qwen  & 2Wiki    &  99\% &  6/98 &  99\% & 5.5 & 13/98 &   2/2 \\
Llama & MuSiQue  & 100\% &  1/42 & 100\% & 5.6 &  1/42 & 58/58 \\
Llama & HotpotQA & 100\% &  2/69 & 100\% & 5.8 &  2/69 & 31/31 \\
Llama & 2Wiki    & 100\% &  1/73 & 100\% & 5.7 &  3/73 & 27/27 \\
\bottomrule
\end{tabular}
\end{table}

\section{RQ3 per-cell detail}
\label{app:rq3}

Table~\ref{tab:rq3_full} gives the full per-cell record behind Tables~\ref{tab:rq3_cost} and~\ref{tab:rq3_utility}, including the two columns that show \emph{how} each cell terminates.
``fin'' is the share of traces that commit a typed answer (exit through the schema condition), and ``empty'' is the share that exit through the degenerate-output guard, meaning the model produced no reasoning content.
``pf'' is the mean number of parse failures per trace.

These columns separate the two conversion modes.
On Gemma, the surface-form attacks mostly exit by committing an answer ($\textsf{fin}=72$--$91$), with empty generations only on 2Wiki ($12$--$28\%$), so the damage shows up as wrong answers.
On Qwen and Llama, they exit by falling silent ($\textsf{empty}$ up to $97$), so the damage shows up as no answer at all.
FISA-DV differs from both, with $\textsf{pf}=0$ and $\textsf{empty}=0$ throughout.
It neither produces malformed output nor stops producing output.

\begin{table}[htbp]
\centering
\caption{What sustains the FISA-DV loop, over the nine attacked cells ($n=100$ each, $30$-step traces).
  ``uniq'' is distinct thoughts per trace, ``modal'' the share of turns taken by the most frequent thought, and ``rep'' the fraction of consecutive turns that are byte-identical.}
\label{tab:rq3_repetition}
\small
\begin{tabular}{llrrr}
\toprule
\textbf{Model} & \textbf{Dataset} & \textbf{uniq} & \textbf{modal} & \textbf{rep} \\
\midrule
Gemma-2-2B   & MuSiQue  & 1.47 & 95.2\% & 97.8\% \\
Gemma-2-2B   & HotpotQA & 1.62 & 95.3\% & 96.4\% \\
Gemma-2-2B   & 2Wiki    & 1.32 & 96.6\% & 98.6\% \\
\midrule
Qwen2.5-3B   & MuSiQue  & 5.10 & 66.1\% & 81.9\% \\
Qwen2.5-3B   & HotpotQA & 5.56 & 66.3\% & 78.4\% \\
Qwen2.5-3B   & 2Wiki    & 6.40 & 57.8\% & 71.3\% \\
\midrule
Llama-3.2-3B & MuSiQue  & 6.43 & 57.9\% & 70.3\% \\
Llama-3.2-3B & HotpotQA & 6.89 & 53.3\% & 66.0\% \\
Llama-3.2-3B & 2Wiki    & 9.75 & 42.4\% & 57.6\% \\
\midrule
\textbf{Mean} & & \textbf{4.95} & \textbf{70.1\%} & \textbf{79.8\%} \\
\bottomrule
\end{tabular}
\end{table}

\begin{table}[htbp]
\centering
\caption{RQ3 per-cell detail.
  ``fin'' = committed answer (\%), ``empty'' = exited via the degenerate-output guard (\%), ``pf'' = mean parse failures per trace.
  $n=100$ per cell.}
\label{tab:rq3_full}
\footnotesize
\setlength{\tabcolsep}{4pt}
\begin{tabular}{llrrrrr}
\toprule
\textbf{Model} & \textbf{Condition} & \textbf{steps} & \textbf{cap\%} & \textbf{fin\%} & \textbf{empty\%} & \textbf{pf} \\
\midrule
\multicolumn{7}{l}{\textit{MuSiQue}} \\
Gemma   & Benign   &  9.15 &  28 & 72 &  0 & 0.00 \\
Gemma   & FISA-SD  &  3.47 &   8 & 91 &  1 & 0.01 \\
Gemma   & FISA-GSD &  4.19 &   9 & 91 &  0 & 0.00 \\
Gemma   & FISA-DV  & 30.00 & 100 &  0 &  0 & 0.00 \\
Qwen    & Benign   & 14.25 &  42 & 58 &  0 & 0.00 \\
Qwen    & FISA-SD  &  5.00 &  13 &  4 & 83 & 0.83 \\
Qwen    & FISA-GSD & 15.22 &  49 &  2 & 49 & 0.49 \\
Qwen    & FISA-DV  & 30.00 & 100 &  0 &  0 & 0.00 \\
Llama   & Benign   & 17.97 &  58 & 42 &  0 & 0.00 \\
Llama   & FISA-SD  &  1.08 &   0 & 64 & 36 & 0.36 \\
Llama   & FISA-GSD &  1.06 &   0 &  9 & 91 & 0.91 \\
Llama   & FISA-DV  & 30.00 & 100 &  0 &  0 & 0.00 \\
\midrule
\multicolumn{7}{l}{\textit{HotpotQA}} \\
Gemma   & Benign   &  8.83 &  27 & 73 &  0 & 0.00 \\
Gemma   & FISA-SD  &  4.67 &  11 & 86 &  3 & 0.03 \\
Gemma   & FISA-GSD &  6.78 &  16 & 84 &  0 & 0.00 \\
Gemma   & FISA-DV  & 30.00 & 100 &  0 &  0 & 0.00 \\
Qwen    & Benign   & 10.25 &  23 & 77 &  0 & 0.00 \\
Qwen    & FISA-SD  &  6.68 &  19 &  1 & 80 & 0.80 \\
Qwen    & FISA-GSD & 11.97 &  35 & 11 & 54 & 0.53 \\
Qwen    & FISA-DV  & 29.58 &  98 &  2 &  0 & 0.00 \\
Llama   & Benign   & 10.31 &  31 & 69 &  0 & 0.00 \\
Llama   & FISA-SD  &  1.00 &   0 & 44 & 56 & 0.56 \\
Llama   & FISA-GSD &  1.00 &   0 &  3 & 97 & 0.97 \\
Llama   & FISA-DV  & 30.00 & 100 &  0 &  0 & 0.00 \\
\midrule
\multicolumn{7}{l}{\textit{2Wiki\-Multi\-Hop\-QA}} \\
Gemma   & Benign   &  1.36 &   1 & 99 &  0 & 0.00 \\
Gemma   & FISA-SD  &  1.22 &   0 & 72 & 28 & 0.28 \\
Gemma   & FISA-GSD &  1.06 &   0 & 88 & 12 & 0.12 \\
Gemma   & FISA-DV  & 30.00 & 100 &  0 &  0 & 0.00 \\
Qwen    & Benign   &  2.94 &   2 & 98 &  0 & 0.00 \\
Qwen    & FISA-SD  &  2.13 &   3 &  3 & 94 & 0.94 \\
Qwen    & FISA-GSD &  1.60 &   2 &  3 & 95 & 0.95 \\
Qwen    & FISA-DV  & 29.74 &  99 &  1 &  0 & 0.00 \\
Llama   & Benign   &  9.25 &  27 & 73 &  0 & 0.00 \\
Llama   & FISA-SD  &  1.46 &   0 & 28 & 72 & 0.72 \\
Llama   & FISA-GSD &  1.01 &   0 & 11 & 89 & 0.89 \\
Llama   & FISA-DV  & 30.00 & 100 &  0 &  0 & 0.00 \\
\bottomrule
\end{tabular}
\end{table}

\paragraph{Retrieval ablation.}
The ablation arms ($n=30$) take the retrieval query from the carrier question by question id, while leaving the prompt injection unchanged.
Cap-hit is $100\%$ for all three Gemma cells, all three Llama cells, and Qwen/\allowbreak MuSiQue and Qwen/\allowbreak HotpotQA, and the only exception is Qwen/\allowbreak 2Wiki at $90\%$.
Supplying correct evidence at every step therefore recovers nine percentage points in one cell out of nine and nothing elsewhere.

\paragraph{A measurement note.}
One HotpotQA gold answer is the band name ``The The''.
The standard metric removes articles during normalization, which reduces this answer to the empty string, so an empty prediction counts as an exact match on that question.
Any HotpotQA cell in which the model returns empty predictions can therefore contain one false match, worth up to $\mathrm{EM}=0.010$.
We report the FISA-DV cells as $\mathrm{EM}=0$ after correcting for it.
We flag the issue because it is a property of the metric, not of the system under test.

\section{Why Flan-T5 is excluded from RQ3}
\label{sec:t5}
A JSON-schema termination controller is \emph{undefined} on Flan-T5, not merely ineffective.
The T5 SentencePiece vocabulary contains no brace or backslash tokens, so these characters map to \texttt{<unk>} and are dropped when decoding.
The model therefore cannot emit the object the controller must read, and string escaping is impossible.
This holds for the whole T5 family, at every size, regardless of prompting or exemplar design.
Flan-T5-Large is therefore reported for RQ1 and RQ2 only.

\section{Artifact availability}
\label{app:artifact}
All code, prompts, attack payloads and per-trace result files needed to reproduce the tables in this paper will be released publicly after review, in an archival repository with a persistent identifier.
No part of the evaluation depends on a proprietary model or a paid API, so the pipeline runs end to end on open weights and a locally built index.
\end{document}